\documentclass[acmsmall,nonacm]{acmart}

\usepackage{tabularx}
\usepackage{booktabs}
\usepackage{multirow}
\usepackage{tikz}
\usetikzlibrary{positioning,arrows.meta,fit,calc}
\newcolumntype{Y}{>{\raggedright\arraybackslash}X}

\setcopyright{none}

\begin{document}

\title{Agentic AI in System-on-Chip Design and Verification: A Survey}

\author{Muhammed Kawser Ahmed}
\email{muhammed.kawsera@ufl.edu}
\affiliation{%
  \institution{University of Florida}
  \city{Gainesville}
  \state{FL}
  \country{USA}}

\author{Forcha Peter}
\affiliation{%
  \institution{University of Florida}
  \city{Gainesville}
  \state{FL}
  \country{USA}}

\author{Zhaoqi Wang}
\email{wangzhaoqi@ufl.edu}
\affiliation{%
  \institution{University of Florida}
  \city{Gainesville}
  \state{FL}
  \country{USA}}

\author{Christophe Bobda}
\email{cbobda@ufl.edu}
\affiliation{%
  \institution{University of Florida}
  \city{Gainesville}
  \state{FL}
  \country{USA}}

\renewcommand{\shortauthors}{Ahmed et al.}

\begin{abstract}
Large language models (LLMs) can write hardware description code, but a single model response rarely meets the correctness, timing, and security requirements of a System-on-Chip (SoC). Recent work therefore places LLMs inside agents that plan, call electronic design automation (EDA) tools, read the results, and revise their own output. This survey reviews agentic AI across the SoC lifecycle: register-transfer level (RTL) generation, functional and formal verification, flow automation, design space exploration, physical and analog design, and security verification. We organize the literature along three axes: the degree of autonomy, the agent organization, and the \emph{oracle}, meaning the tool or model that decides whether an output is acceptable. We argue that the oracle is the most informative of the three. A simple probabilistic model shows why: additional iterations raise the chance that an agent returns an answer, but only a stronger oracle raises the chance that a returned answer is correct. We then examine the security of the agents themselves, including prompt injection, poisoned models, and misuse, and the hardware and runtime support needed to execute agents on SoC platforms. A comparison of reported results shows that systems exceeding 95\% on module-level benchmarks coexist with pass rates of at most 34\% reported for state-of-the-art models on a broader industrial-style suite. We close with open problems in oracle independence, repository-scale design, evaluation, and secure tool access.
\end{abstract}



\maketitle

\section{Introduction}
\label{sec:introduction}

A modern System-on-Chip (SoC) integrates processors, accelerators, memories, interconnect, and third-party intellectual property (IP) blocks on one die. Designing one requires a specification, register-transfer level (RTL) code, verification collateral, tool scripts, and a physical implementation, all of which must stay consistent as the design changes. Verification alone is commonly reported to consume 60--70\% of development effort~\cite{prov,uvm2}. Much of this work consists of reading documents, writing code in specialized languages, running tools, and interpreting their reports.

Large language models (LLMs) are a natural candidate for such tasks. Early studies showed that fine-tuned models could produce useful Verilog~\cite{thakurbench,verigen} and that an engineer conversing with a general-purpose model could take a small processor to tapeout~\cite{chipchat}. They also exposed a limitation. A model that emits code in one pass has no evidence that the code compiles, simulates correctly, or meets its timing target. One analysis found that about 55\% of the errors in LLM-generated Verilog were syntax errors~\cite{rtlfixer}, which a compiler detects immediately.

The field has responded by closing the loop. Instead of returning its first answer, the model is embedded in an \emph{agent} that decomposes a task, invokes compilers, simulators, formal engines, and synthesis tools, observes their output, and revises its work. Agentic systems now address RTL generation~\cite{mage,verilogcoder}, testbench construction~\cite{uvm2}, formal verification~\cite{saarthi}, flow automation~\cite{chateda,autoeda}, design space exploration~\cite{llmdse}, and SoC security verification~\cite{svllm}. The same shift introduces new risks. An agent that reads untrusted documents and executes tools can be manipulated through its inputs~\cite{greshake}, and errors that escape into silicon cannot be patched in the way software can.

\subsection{Relation to Existing Surveys}

Table~\ref{tab:surveys} lists the surveys closest to this one. Most organize the literature by design stage or by model customization technique and treat agents as one method among several. The exceptions are \citet{dawn}, who study agentic EDA through a perception, cognition, and action stack, and \citet{ghosepd}, who focus on agents for physical design research. Surveys of agent security~\cite{dengthreat,heagentsec,duality} do not address hardware design, whereas work on LLMs and chip-design security~\cite{lxmsec} concentrates on the models rather than on tool-using agents.

\begin{table}[t]
\caption{Related surveys and the perspective added by this work.}
\label{tab:surveys}
\small
\begin{tabularx}{\linewidth}{@{}l l Y@{}}
\toprule
Survey & Year & Primary focus \\
\midrule
\citet{llm4eda} & 2023 & LLMs in EDA as assistant chatbots, for HDL and script generation, and for HDL verification and analysis \\
\citet{lxmsec} & 2024 & Security risks and trust in language, multimodal, and circuit models for chip design \\
\citet{pansurvey} & 2025 & Model architecture, model size, and customization for EDA \\
\citet{mirage} & 2025 & Code generation, verification, knowledge retrieval, and optimization, with a five-level roadmap \\
\citet{dawn} & 2025 & Agentic EDA from RTL to GDSII, framed as constrained neuro-symbolic optimization \\
\citet{ghosepd} & 2026 & Agents for physical design research and development \\
\midrule
This survey & 2026 & Agents across SoC design, verification, and security, compared by autonomy, organization, and oracle; security of the agents; platforms that execute them \\
\bottomrule
\end{tabularx}
\end{table}

\subsection{Contributions}

This survey makes four contributions.
\begin{itemize}
  \item We propose a taxonomy of agentic systems for SoC design with three axes: autonomy level, agent organization, and the oracle that accepts or rejects an output (Section~\ref{sec:taxonomy}). A short analysis shows why oracle quality, and not the number of iterations, bounds the correctness of accepted results.
  \item We review agentic methods for RTL generation, verification, implementation, and SoC security, and compare their feedback sources and reported results (Sections~\ref{sec:rtl}--\ref{sec:security}).
  \item We connect two bodies of work that are usually treated separately: agents that secure SoCs, and attacks that target agents. We map these attacks to the stages of the design flow (Section~\ref{sec:agentsecurity}).
  \item We discuss the hardware and runtime requirements of agents that execute on SoCs (Section~\ref{sec:platforms}), analyze current evaluation practice (Section~\ref{sec:evaluation}), and identify open problems (Section~\ref{sec:challenges}).
\end{itemize}

\section{Background and Scope}
\label{sec:background}

\subsection{From Language Models to Agents}

An LLM maps a prompt to a response. It keeps no goal between calls, cannot act on its environment, and does not check whether its response had the intended effect. The classical notion of an agent is broader: \citet{wooldridge} characterize agents by autonomy, reactivity, proactiveness, and social ability. LLM-based agents approximate these properties by surrounding a model with components for planning, memory, and tool use~\cite{wangagents,aboual}.

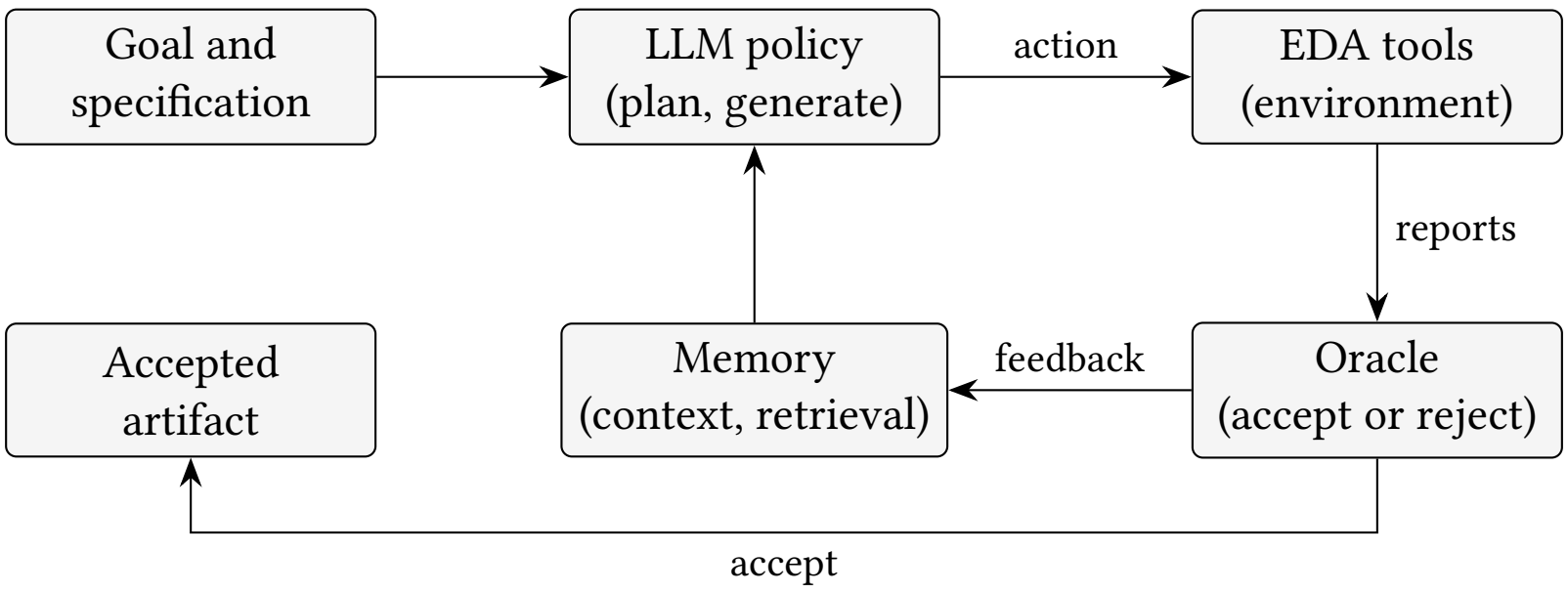
\begin{figure}[t]
\centering
\begin{tikzpicture}[
  font=\small, >={Stealth[length=2mm]},
  box/.style={draw, rounded corners=2pt, align=center, minimum height=9mm, minimum width=25mm, fill=gray!8},
  lab/.style={font=\footnotesize, align=center}]
\node[box] (goal) {Goal and\\specification};
\node[box, right=13mm of goal] (llm) {LLM policy\\(plan, generate)};
\node[box, right=17mm of llm] (tool) {EDA tools\\(environment)};
\node[box, below=12mm of tool] (oracle) {Oracle\\(accept or reject)};
\node[box, below=12mm of llm] (mem) {Memory\\(context, retrieval)};
\node[box, below=12mm of goal] (out) {Accepted\\artifact};
\draw[->] (goal) -- (llm);
\draw[->] (llm) -- node[lab, above] {action} (tool);
\draw[->] (tool) -- node[lab, right] {reports} (oracle);
\draw[->] (oracle) -- node[lab, above] {feedback} (mem);
\draw[->] (mem) -- (llm);
\draw[->] (oracle.south) -- ++(0,-5mm) -| node[lab, pos=0.25, below] {accept} (out.south);
\end{tikzpicture}
\caption{An agent loop for SoC design. The LLM policy proposes actions, EDA tools execute them, and an oracle decides whether the result is accepted or returned as feedback.}
\Description{Block diagram. A goal feeds an LLM policy, which sends actions to EDA tools. Tool reports go to an oracle. The oracle either sends feedback through memory back to the policy or accepts the artifact.}
\label{fig:loop}
\end{figure}

We describe such an agent as a loop. Given a goal $g$, at step $t$ the agent holds a memory $m_t$ and selects an action
\begin{equation}
a_t \sim \pi_\theta(\,\cdot \mid g, m_t), \qquad o_t = E(a_t), \qquad m_{t+1} = U(m_t, a_t, o_t),
\label{eq:loop}
\end{equation}
where $\pi_\theta$ is the policy induced by the LLM and its prompts, $E$ is the environment, and $U$ updates the memory. In SoC design, $E$ consists largely of EDA tools, and the observation $o_t$ is a compiler message, a simulation trace, a coverage report, or a timing report. The loop ends when an acceptance test succeeds or a budget is exhausted. Figure~\ref{fig:loop} illustrates the structure.

Several general techniques recur in the systems we review. ReAct interleaves reasoning steps with actions and observations~\cite{react}. Toolformer~\cite{toolformer} and Gorilla~\cite{gorilla} train models to call external interfaces, and MRKL~\cite{mrkl} routes queries between neural and symbolic modules. Reflexion stores verbal feedback from failed attempts and reuses it in later trials without updating model weights~\cite{reflexion}. Generative agents retrieve and reflect on a stream of stored experiences~\cite{genagents}, and Voyager accumulates an expanding library of executable skills~\cite{voyager}. Retrieval-augmented generation supplies documents that the model has not memorized, which is important for proprietary tools and design-specific conventions.

\subsection{Multi-Agent Organization}

A multi-agent system divides work among several LLM-driven roles that communicate~\cite{guomas}. HuggingGPT uses a central controller that plans a task and delegates subtasks to specialized models~\cite{hugginggpt}. CAMEL studies cooperation between role-playing agents~\cite{camel}. AutoGen provides a programmable conversation layer in which agents combine model calls, tool execution, and human input~\cite{autogen}. MetaGPT encodes standard operating procedures and requires structured intermediate artifacts in order to limit cascading errors~\cite{metagpt}. Hardware teams already separate design from verification, so this style of organization transfers naturally. It does not guarantee independence, however, because several roles are often played by the same underlying model.

\subsection{The SoC Design Flow}

\begin{figure}[t]
\centering
\begin{tikzpicture}[
  font=\footnotesize, >={Stealth[length=2mm]},
  st/.style={draw, rounded corners=2pt, align=center, minimum height=10mm, text width=19.5mm, fill=gray!8},
  ag/.style={draw, dashed, rounded corners=2pt, align=center, minimum height=11mm, text width=19.5mm}]
\node[st] (spec) {Specification};
\node[st, right=6mm of spec] (rtl) {RTL design};
\node[st, right=6mm of rtl] (ver) {Verification};
\node[st, right=6mm of ver] (syn) {Synthesis};
\node[st, right=6mm of syn] (pd) {Physical design};
\foreach \a/\b in {spec/rtl, rtl/ver, ver/syn, syn/pd} \draw[->] (\a) -- (\b);
\node[ag, below=8mm of rtl] (a1) {Generation agents (Sec.~\ref{sec:rtl})};
\node[ag, below=8mm of ver] (a2) {Verification agents (Sec.~\ref{sec:verification})};
\node[ag, below=8mm of syn] (a3) {Exploration agents (Sec.~\ref{sec:dse})};
\node[ag, below=8mm of pd] (a4) {Flow and layout agents (Sec.~\ref{sec:implementation})};
\node[ag, below=8mm of spec] (a0) {Specification analysis};
\foreach \a/\b in {a0/spec, a1/rtl, a2/ver, a3/syn, a4/pd} \draw[<->, dashed] (\a) -- (\b);
\node[draw, rounded corners=2pt, fill=gray!20, minimum height=6mm, align=center, fit=(a0.south west)(a4.south east), inner sep=0pt, yshift=-7mm, minimum width=1mm] (sec) {};
\node at (sec.center) {SoC security verification and security of the agents (Sec.~\ref{sec:security})};
\end{tikzpicture}
\caption{Simplified SoC design flow and the agent classes that act on each stage. Security spans all stages.}
\Description{Five stages in sequence: specification, RTL design, verification, synthesis, and physical design. Each stage is linked to a class of agents, and a security bar spans all of them.}
\label{fig:flow}
\end{figure}
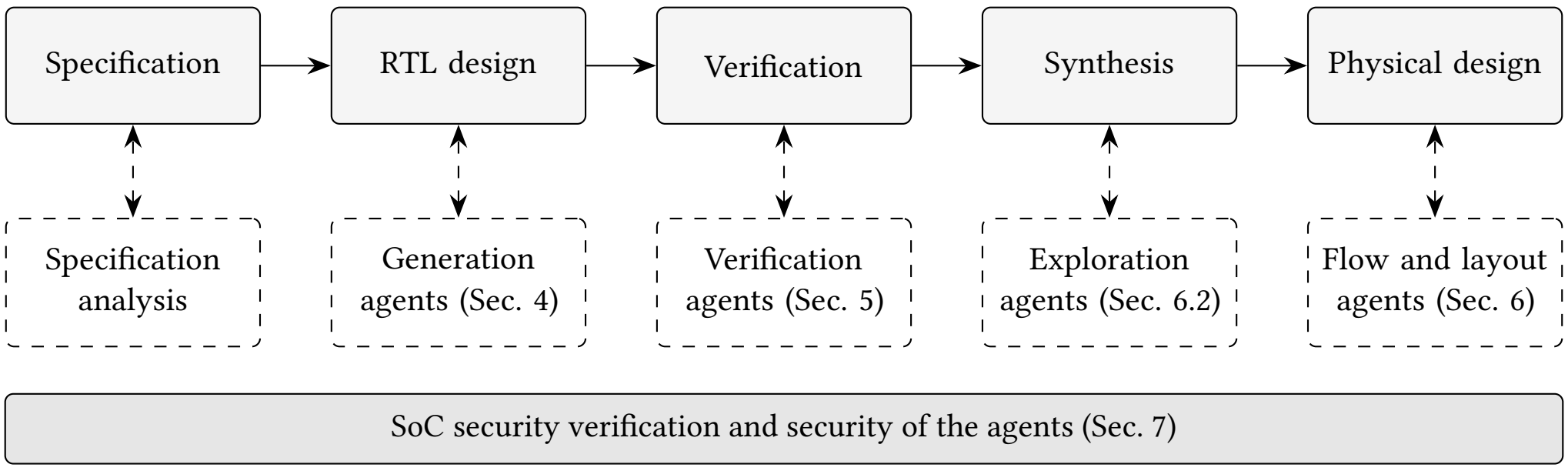

Figure~\ref{fig:flow} shows a simplified SoC flow and the sections of this survey that cover each stage. A specification is refined into RTL, which is verified by simulation, assertions, and formal methods. Synthesis maps the RTL to a gate-level netlist, and physical design produces the layout. Power, performance, and area (PPA) become measurable only after synthesis and are accurate only after routing. Two properties of this flow shape every system discussed below. First, the available feedback differs greatly in cost: a compiler responds in seconds, whereas place and route may take hours or days. Second, the stages interact, so a decision that appears correct in RTL may fail to meet timing much later.

\subsection{Scope and Selection}
\label{sec:scope}

This is a structured narrative survey and not a systematic review with exhaustive database screening. We include work that (i)~applies LLMs to a task in the SoC design, verification, implementation, or security flow and either operates in a closed loop with tools or provides a model, dataset, or benchmark on which such loops depend; (ii)~studies the security of LLM agents in a way that applies to design flows; or (iii)~concerns hardware and runtime support relevant to executing agents. The area moves quickly, and a substantial share of the cited work consists of preprints. Unless stated otherwise, all quantitative results are those reported by the original authors. We did not reproduce them, and differences in models, prompts, and benchmark versions limit direct comparison.

\section{A Taxonomy of Agentic Systems for SoC Design}
\label{sec:taxonomy}

\begin{figure}[t]
\centering
\begin{tikzpicture}[
  font=\footnotesize,
  root/.style={draw, rounded corners=2pt, fill=gray!20, align=center, minimum height=7mm, text width=70mm},
  ax/.style={draw, rounded corners=2pt, fill=gray!10, align=center, minimum height=8mm, text width=38mm},
  leaf/.style={align=left, text width=38mm, anchor=north}]
\node[root] (r) {Agentic systems for SoC design};
\node[ax, below=8mm of r] (b) {Agent organization};
\node[ax, left=4mm of b] (a) {Autonomy level};
\node[ax, right=4mm of b] (c) {Oracle};
\foreach \x in {a,b,c} \draw (r.south) -- ++(0,-4mm) -| (\x.north);
\node[leaf] at ([yshift=-2mm]a.south) {L0: one-shot generation\\L1: tool-in-the-loop repair\\L2: planned multi-step task\\L3: flow orchestration\\L4: goal-driven sign-off};
\node[leaf] at ([yshift=-2mm]b.south) {Single agent with tools\\Role-based team\\Generator and critic\\Controller and workers\\Population-based search};
\node[leaf] at ([yshift=-2mm]c.south) {Syntax: compiler, lint\\Simulation: testbench\\Formal: model checking\\Physical: PPA reports\\Learned: LLM judge};
\end{tikzpicture}
\caption{Three axes for comparing agentic systems in SoC design.}
\Description{A tree with three branches: autonomy level from L0 to L4, agent organization with five patterns, and oracle with five types.}
\label{fig:taxonomy}
\end{figure}
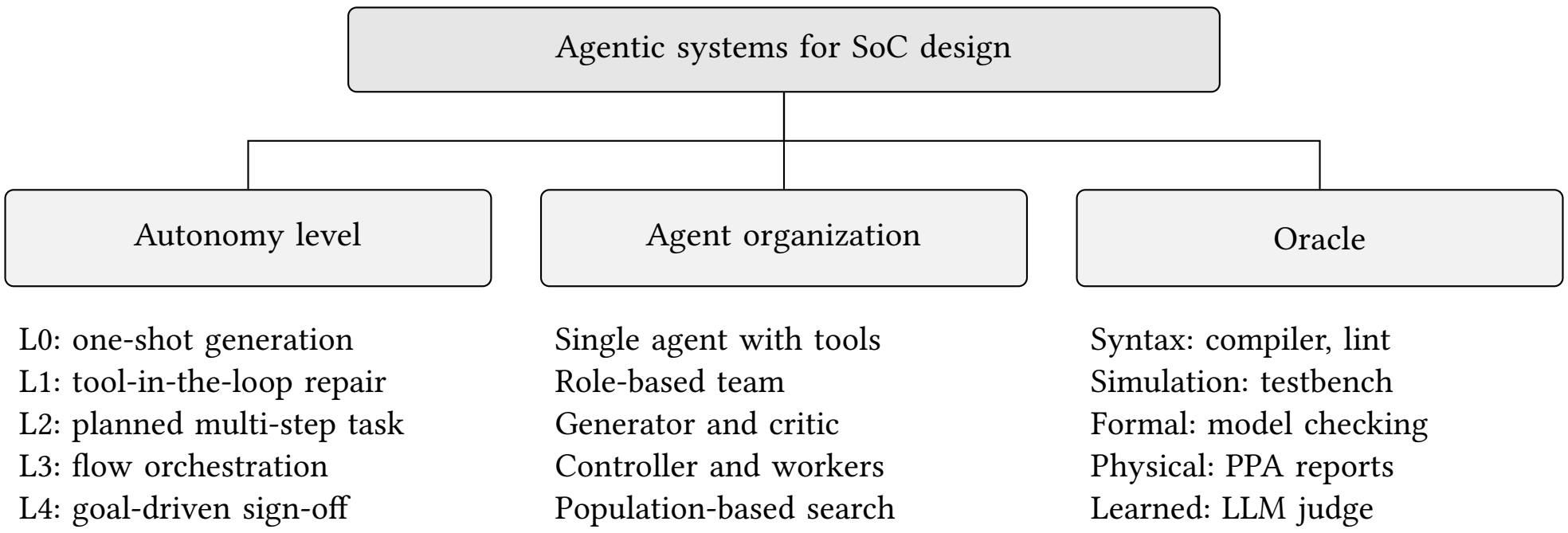

Systems described as ``agentic'' range from a retry loop around a compiler to teams of agents that drive an entire flow. We separate them along three axes, summarized in Figure~\ref{fig:taxonomy}.

\subsection{Autonomy Levels}

Staged roadmaps for AI in EDA have been proposed before~\cite{mirage,dawn}. Ours is defined operationally, by what the system may do without a person.
\begin{description}
  \item[L0, one-shot generation.] The model produces an artifact without tool feedback. Fine-tuned RTL models used on their own belong here.
  \item[L1, tool-in-the-loop repair.] The model revises one artifact in response to tool messages. The task and the stopping rule are fixed by the developer.
  \item[L2, planned multi-step task.] One or more agents decompose a task, choose among several tools, and coordinate intermediate artifacts within one design stage.
  \item[L3, flow orchestration.] Agents select and sequence tools across several stages, such as from RTL to layout.
  \item[L4, goal-driven sign-off.] Agents pursue a product-level goal and assemble the sign-off evidence, and people act only as approvers.
\end{description}
Most work reviewed here is at L1 or L2, and a smaller group reaches L3. We found no system that demonstrates L4 on an industrial SoC.

\subsection{Agent Organization}

A \emph{single agent} keeps all context in one place, which is simple but fills the context window with unrelated tool output. A \emph{role-based team} assigns generation, testing, and debugging to separate prompts. A \emph{generator-critic} pair makes review explicit. A \emph{controller-worker} design lets one agent plan and others execute. \emph{Population-based search} maintains many candidates and uses the LLM as a proposal or mutation operator. These patterns can be combined.

\subsection{Oracles and Why They Matter}
\label{sec:oracle}

We use \emph{oracle} for whatever accepts or rejects an agent's output. The following idealized model clarifies its role. Suppose that each candidate is independently correct with probability $p$. The oracle accepts an incorrect candidate with probability $\alpha$ (a false accept) and rejects a correct one with probability $\beta$ (a false reject). A candidate is therefore accepted with probability
\begin{equation}
q = p(1-\beta) + (1-p)\alpha ,
\label{eq:accept}
\end{equation}
and an agent that samples up to $k$ candidates returns an answer with probability $1-(1-q)^k$, which approaches one as $k$ grows. The probability that a returned answer is correct is
\begin{equation}
P(\text{correct} \mid \text{accepted}) = \frac{p(1-\beta)}{p(1-\beta) + (1-p)\alpha},
\label{eq:precision}
\end{equation}
which does not depend on $k$. For example, with $p=0.3$ and $\beta=0$, an oracle with $\alpha=0.2$ yields correct accepted answers about 68\% of the time, and an oracle with $\alpha=0.02$ yields them about 96\% of the time. No number of retries closes that gap.

Real agents violate the independence assumption. Feedback makes later attempts better than earlier ones, which effectively raises $p$. It can also teach the agent to satisfy a weak test without implementing the intended function, which effectively raises $\alpha$. The qualitative conclusion remains: iteration improves the \emph{yield} of an agent, and the oracle bounds its \emph{trustworthiness}.

Oracles differ in strength and cost, as Table~\ref{tab:oracles} shows. They also differ in \emph{independence}. If one model writes both the RTL and the testbench from the same misreading of the specification, the two will agree and the error will pass. We return to this common-mode failure in Section~\ref{sec:challenges}.

\begin{table}[t]
\caption{Oracles used by agentic systems for SoC design.}
\label{tab:oracles}
\small
\begin{tabularx}{\linewidth}{@{}l Y Y l@{}}
\toprule
Oracle & What it can establish & Main limitation & Cost \\
\midrule
Compiler, lint & Syntax and basic structural rules & Says nothing about function & Very low \\
Simulation & Expected behavior on tested inputs & Limited by stimulus and by the reference model & Low to medium \\
Formal analysis & A property holds in all reachable states of the model, when the proof completes & Requires correct, non-vacuous properties; limited capacity & Medium to high \\
Coverage & Which behaviors were exercised & Measures activity, not correctness & Medium \\
Synthesis, layout & PPA and implementability & Slow; does not check function & High \\
LLM judge & Plausibility and style; flexible across tasks & No guarantee; may share errors with the generator & Low \\
\bottomrule
\end{tabularx}
\end{table}

\section{Agentic RTL Generation}
\label{sec:rtl}

RTL generation is the most active area in the literature. We first cover the models and data on which agents build, then move from single-agent repair to multi-agent systems and search. Table~\ref{tab:rtl} compares representative agentic systems.

\subsection{Models and Data}

\citet{thakurbench} fine-tuned open models on Verilog from GitHub and textbooks and found that fine-tuning improved both syntactic and functional correctness. VeriGen extended this line and reported that a fine-tuned 16-billion-parameter CodeGen model slightly outperformed GPT-3.5-turbo on its test suite~\cite{verigen}. ChipNeMo applied domain-adaptive pretraining and retrieval to industrial tasks, namely an engineering chatbot, EDA script generation, and bug summarization~\cite{chipnemo}.

Later work concentrated on data quality, because public Verilog is scarce and uneven. RTLCoder trained a 7-billion-parameter model on a generated instruction dataset and quantized it to 4~GB so that it can run on a laptop, which keeps design data local~\cite{rtlcoder}. CodeV observed that LLMs summarize real hardware code better than they write it, and it therefore built training pairs by summarizing collected code at several levels~\cite{codev}. OriGen combined code-to-code augmentation with self-reflection on compiler feedback~\cite{origen}. CraftRTL addressed Karnaugh maps, state diagrams, and waveforms by constructing data that is correct by construction, and it added targeted repair examples~\cite{craftrtl}. RTL++ added textual control-flow and data-flow graphs to the training context~\cite{rtlpp}. \citet{datacentric} aligned natural language, Verilog, and EDA scripts during data augmentation and then searched over generated variants for better PPA. VerilogDB contributed 20,392 preprocessed Verilog samples that were checked for syntax and passed through logic synthesis~\cite{verilogdb}.

Two approaches bring downstream objectives into training or decoding. BetterV uses a generative discriminator to steer generation toward goals such as fewer netlist nodes~\cite{betterv}. VeriRL applies reinforcement learning with a trace-back rescoring mechanism that addresses sparse and noisy rewards~\cite{verirl}. Such models are L0 systems when used alone, but they can replace the general-purpose model inside an agent.

\subsection{Single-Agent Repair Loops}

The simplest agent returns tool messages to the model. AutoChip feeds compilation errors and simulation mismatches back to the LLM and reported 24.2\% more accurate Verilog with compiler context~\cite{autochip}. RTLFixer combines ReAct prompting with retrieval of guidance for syntax errors, and it corrected about 98.5\% of the compilation errors in a set of 212 faulty implementations~\cite{rtlfixer}. VeriAssist generates RTL together with testbenches, reasons through the behavior of the code at successive time steps, and corrects itself using compilation and simulation results~\cite{veriassist}. ReChisel applies reflection to Chisel and adds an escape mechanism for loops that stop making progress~\cite{rechisel}. MEIC iterates on both syntactic and functional bugs and reported fix rates of 93\% and 78\%, respectively, on 178 common RTL errors~\cite{meic}.

These results share a pattern. Syntax errors are nearly solved by a compiler in the loop because the oracle is exact, cheap, and local. Functional errors remain harder because the feedback only shows \emph{that} an output differs and not \emph{why}.

\subsection{Multi-Agent Systems}

Multi-agent systems attempt to turn coarse feedback into precise guidance. VerilogCoder plans with a graph that relates tasks to circuit elements, and it debugs with a tool that traces waveforms through the abstract syntax tree. It reported 94.2\% correctness on the VerilogEval-Human v2 benchmark~\cite{verilogcoder}. MAGE divides the work among agents for RTL generation, testbench generation, judging, and debugging. It samples candidates at high temperature, and it compares states at checkpoints so that the debugging agent sees where behavior first diverges. It reported 95.7\% on the same benchmark~\cite{mage}. In both cases the main contribution is a better observation $o_t$ in Equation~\eqref{eq:loop}, and not only a larger number of agents.

Other systems vary the interaction itself. AIVRIL2 corrects syntax first and function second, supports both Verilog and VHDL, and does not depend on a particular LLM~\cite{aivril}. CoopetitiveV, first released as PromptV, argues that purely cooperative agents propagate each other's errors, and it introduces competition between agents to counter this effect~\cite{coopetitive}. RTLSquad assigns squads to exploration, implementation, and verification, and it preserves their dialogue as a record of design decisions~\cite{rtlsquad}. VeriMaAS composes the workflow automatically by using feedback from HDL tools, and it reported a 5--7\% improvement in pass@$k$ over fine-tuned baselines with only a few hundred training examples~\cite{verimaas}. ACE-RTL couples an RTL-specialized model with a frontier reasoning model through generator, reflector, and coordinator components~\cite{acertl}. Veri-Sure aligns agents through an explicit design contract, limits edits by means of static dependency slicing, and combines trace analysis with formal verification~\cite{verisure}.

Veri-Sure also names a failure that is specific to long loops. When an agent rewrites a whole file at each step, it may break parts that already worked, and the original intent may drift as it is reinterpreted at each handoff. Localized patches and persistent contracts are practical answers to this problem.

\subsection{Scaling to Complex Specifications and Designs}

Real specifications are long documents with tables and figures. Spec2RTL-Agent turns them into a structured implementation plan and generates synthesizable C++ for high-level synthesis (HLS) rather than writing RTL directly. It reported up to 75\% fewer human interventions than existing methods~\cite{spec2rtl}. \citet{swaroopa} independently found that the path through HLS outperformed direct Verilog generation for combinational circuits, with a pass@1 score of 0.86. AutoSilicon decomposes large tasks and tests each part in a compilation and simulation environment, and it scaled to projects of more than 10,000 tokens~\cite{autosilicon}. At the chiplet level, MAHL uses six agents for hierarchical description, retrieval, validation, and exploration, and it raised pass@5 on real chiplet designs from 0 to 0.72 in the best case~\cite{mahl}.

Case studies show what is feasible with substantial human guidance. Chip-Chat co-designed an 8-bit accumulator-based processor that was sent to tapeout in a 130~nm process~\cite{chipchat}. \citet{snn} used natural-language prompts to produce a programmable recurrent spiking neural network, validated it on an FPGA, and submitted it to a shared tapeout. GPT4AIGChip targeted AI accelerators by using demonstration-augmented prompts~\cite{gpt4aigchip}.

\subsection{Search-Based Optimization}

Correct RTL is not necessarily good RTL. ChipGPT generates several candidate programs, corrects them, and searches the resulting space for the best design under a target metric~\cite{chipgpt}. EvolVE compares evolutionary strategies and found that Monte Carlo tree search favors functional correctness, whereas idea-guided refinement favors optimization. It reported 98.1\% on VerilogEval v2 and a geometric-mean reduction of 17\% in the PPA product on its own industry-scale suite~\cite{evolve}. Search is expensive because every candidate must be checked, so the cost of the oracle determines how much search is affordable.

\begin{table}[t]
\caption{Representative agentic systems for RTL generation. Results are as reported by the authors and use different models and benchmark versions, so rows are not directly comparable. VE denotes VerilogEval.}
\label{tab:rtl}
\footnotesize
\begin{tabularx}{\linewidth}{@{}l l l Y Y@{}}
\toprule
System & Level & Organization & Oracle or feedback & Reported result \\
\midrule
AutoChip~\cite{autochip} & L1 & Single & Compiler, simulation & 24.2\% more accurate Verilog with compiler context \\
RTLFixer~\cite{rtlfixer} & L1 & Single & Compiler, retrieval & 98.5\% of compilation errors fixed (212 cases) \\
VeriAssist~\cite{veriassist} & L1 & Single & Simulation, self-verification & Improved syntax and function over prior LLM use \\
ReChisel~\cite{rechisel} & L1 & Reflection & Compiler, simulation & Comparable to Verilog agents, for Chisel \\
AIVRIL2~\cite{aivril} & L2 & Team & EDA tool logs & VE-Human: 77\% (Verilog), 66\% (VHDL) \\
VerilogCoder~\cite{verilogcoder} & L2 & Team & Syntax, simulation, waveform tracing & 94.2\% on VE-Human v2 \\
MAGE~\cite{mage} & L2 & Team & Testbench, state checkpoints & 95.7\% on VE-Human v2 \\
CoopetitiveV~\cite{coopetitive} & L2 & Competitive team & Agent critique and correction & Pass@10 of 99.1\% on VE-Human \\
Spec2RTL-Agent~\cite{spec2rtl} & L2 & Team & Reflection, HLS path & Up to 75\% fewer human interventions \\
ACE-RTL~\cite{acertl} & L2 & Generator, reflector, coordinator & Simulation & Up to 41.02\% pass-rate improvement on CVDP \\
Veri-Sure~\cite{verisure} & L2 & Team with contract & Trace analysis, formal & State of the art on an extended VE v2 \\
EvolVE~\cite{evolve} & L2 & Population search & Structured testbench, PPA & 98.1\% on VE v2; 92\% on RTLLM v2 \\
\bottomrule
\end{tabularx}
\end{table}

\subsection{Discussion}

Three observations follow. First, progress has come mainly from richer feedback, such as waveform tracing, state checkpoints, and formal traces. Second, reported scores on module-level benchmarks are close to saturation, which makes further comparison on them uninformative (Section~\ref{sec:evaluation}). Third, most systems receive a clear problem statement and a golden testbench at evaluation time. Neither is available in a real project, where the specification is ambiguous and the testbench must also be written.

\section{Agentic Verification}
\label{sec:verification}

Verification agents face a problem that generation agents can partly avoid: their product \emph{is} the oracle. A wrong assertion or testbench may hide bugs instead of revealing them. Table~\ref{tab:verification} compares representative systems.

\subsection{Assertion Generation}

SystemVerilog assertions (SVAs) express temporal properties for simulation and formal tools. We group the literature by the source from which the intended behavior is taken.

\textbf{From the specification.} AssertLLM processes complete specification documents, including waveform diagrams, converts them into structured descriptions, and then generates assertions with a customized model~\cite{assertllm}. Spec2Assertion works before RTL exists and uses progressive regularization with chain-of-thought prompting. It reported 70\% more syntactically correct assertions than a recent baseline~\cite{spec2assertion}. LAAG-RV generates assertions from natural language and uses a one-time Verilog loop for signal synchronization, with later corrections driven by simulator failures~\cite{laagrv}.

\textbf{From the RTL.} \citet{usingfv} refined a rule set for GPT-4 and extended the AutoSVA framework. Their generated properties exposed a bug in the CVA6 RISC-V core, and the authors observed that GPT-4 could produce correct assertions even for flawed RTL. This matters because properties derived from the implementation risk restating its errors. PALM combines program analysis with LLM methods for crafting assertions~\cite{palm}.

\textbf{From both.} AssertionForge builds a knowledge graph from the specification and fuses it with information extracted from the RTL, so that properties can refer to internal signals~\cite{assertionforge}. CoverAssert adds a loop around existing generators: it clusters assertions by semantic and structural features, maps them to the specification, and uses functional coverage to direct the LLM to uncovered points~\cite{coverassert}.

Fine-tuning is constrained by data. VERT provides an open dataset of code snippets paired with assertions, and it reported that fine-tuned open models outperformed GPT-4o by up to 24.14\%~\cite{vert}.

\subsection{Formal Verification}

\citet{domainfv} found that strong models produced syntactically correct assertions but did not always reflect the user's intent. FVEval confirmed the need for structured evaluation, with tasks that range from translating natural language into assertions to proposing assertions directly from RTL~\cite{fveval}. Saarthi moves from single assertions to an end-to-end workflow in which agents plan, write properties, run the formal tool, and iterate~\cite{saarthi}. A related effort closes coverage: agents analyze formal coverage, identify gaps, and generate the missing properties~\cite{covclosure}.

Formal tools offer the strongest oracle in Table~\ref{tab:oracles}, but only with respect to the properties supplied. A property whose precondition can never occur passes vacuously. Vacuity checks, coverage of the property set, and mutation testing should therefore accompany any proof that an agent presents as evidence.

\subsection{Testbench and Stimulus Generation}

AutoBench generates hybrid testbenches from a description of the design under test~\cite{autobench}. CorrectBench adds validation and correction of the testbench itself. It reported a pass ratio of 70.13\%, compared with 52.18\% for AutoBench and 33.33\% for direct generation~\cite{correctbench}. LLM4DV provides a framework for stimulus generation with LLMs~\cite{llm4dv}, and VerilogReader uses the model to read the code and target unexplored branches~\cite{verilogreader}. PRO-V-R1 trains an open agent with verification-specific rewards. It reached 57.7\% functional correctness and 34.0\% robust fault detection~\cite{prov}, and the gap between these figures shows that a testbench that accepts a correct design may still miss faulty ones.

The Universal Verification Methodology (UVM) dominates industrial practice, and it involves considerable boilerplate. UVLLM integrates LLMs with UVM to test and repair RTL, with fix rates of 86.99\% for syntax errors and 71.92\% for functional errors on its benchmark~\cite{uvllm}. UVM\textsuperscript{2} generates UVM testbenches and refines them with coverage feedback, reaching average code and functional coverage of 87.44\% and 89.58\% on designs of up to 1.6K lines~\cite{uvm2}. UVMarvel extends the approach to subsystems by means of an intermediate representation and a bus protocol library. It reported 95.65\% average code coverage in a 4.5-hour automated run~\cite{uvmarvel}.

\subsection{End-to-End Verification Teams}

MAVF distributes specification parsing, verification strategy, and testbench implementation among agents~\cite{mavf}. \citet{heyai} describe design and verification teams, each with lead, engineer, and critic roles coordinated by a group-chat manager, and an executor agent that runs lint and formal tools. A human can intervene in the loop. The approach reached more than 95\% coverage on five open-source designs. Keeping design and verification in separate teams mirrors industrial practice, although true independence also requires separate interpretations of the specification.

\begin{table}[t]
\caption{Representative LLM-based and agentic systems for verification. Results are as reported by the authors.}
\label{tab:verification}
\footnotesize
\begin{tabularx}{\linewidth}{@{}l l Y Y@{}}
\toprule
System & Product & Oracle or feedback & Reported result \\
\midrule
AssertLLM~\cite{assertllm} & Assertions & Structured specification and waveforms & More accurate than GPT-4o and GPT-3.5 \\
Spec2Assertion~\cite{spec2assertion} & Assertions & Pre-RTL specification & 70\% more syntax-correct assertions \\
CoverAssert~\cite{coverassert} & Assertions & Functional coverage & Average gains of 9.57\% (branch), 9.64\% (statement), 15.69\% (toggle) \\
Saarthi~\cite{saarthi} & Formal proofs & Formal tool, agent review & End-to-end formal workflow \\
Coverage closure~\cite{covclosure} & Properties & Formal coverage & Measurable coverage increase \\
CorrectBench~\cite{correctbench} & Testbenches & Self-validation & 70.13\% pass ratio \\
PRO-V-R1~\cite{prov} & Testbenches & Tool-derived rewards & 57.7\% correctness; 34.0\% robust fault detection \\
UVLLM~\cite{uvllm} & UVM tests, repair & UVM simulation & Fix rates of 86.99\% (syntax), 71.92\% (function) \\
UVM\textsuperscript{2}~\cite{uvm2} & UVM testbenches & Coverage & 87.44\% code, 89.58\% functional coverage \\
UVMarvel~\cite{uvmarvel} & Subsystem UVM & Coverage, signal tracking & 95.65\% average code coverage \\
\citet{heyai} & RTL and proofs & Lint, formal, human review & Over 95\% coverage on five designs \\
\bottomrule
\end{tabularx}
\end{table}

\subsection{Discussion}

Coverage is the most common success metric, but it measures what was exercised and not what was checked. A testbench without effective checkers can reach high code coverage and detect nothing. Fault-based metrics, such as the detection rate on injected bugs, measure the property that matters and should be reported alongside coverage.

\section{Flow Automation, Exploration, and Physical Implementation}
\label{sec:implementation}

\subsection{Tool Flow Automation}

EDA tools are controlled through scripts, usually in Tcl, whose commands differ between vendors and versions. ChatEDA was an early agent for this setting. A fine-tuned model decomposes a request, generates scripts, and executes the flow from RTL to GDSII~\cite{chateda}. AutoEDA exposes EDA tools through servers based on the Model Context Protocol. It reported up to 9.9 times higher accuracy than naive approaches and about 97\% fewer tokens than in-context learning~\cite{autoeda}. ASIC-Agent combines sub-agents for RTL generation, verification, OpenLane hardening, and chip integration in a sandbox, supported by a vector database of documentation and known errors~\cite{asicagent}. For individual scripts, iScript adapts an 8-billion-parameter model to Innovus Tcl and evaluates it with static syntax checks and LLM-based functional assessment~\cite{iscript}.

Standardized tool interfaces reduce the integration effort and let an agent work with structured results instead of raw logs. They also concentrate authority, because whoever controls the tool server or its descriptions can influence the agent (Section~\ref{sec:agentsecurity}).

\subsection{Design Space Exploration}
\label{sec:dse}

Exploration tasks suit agents because the objective is measurable. LLM-DSE tunes HLS directives with four cooperating agents (router, specialists, arbitrator, and critic) and reported a 2.55-fold performance gain over prior methods on the HLSyn dataset~\cite{llmdse}. CRADLE lets a designer steer a generator-critic system in conversation, and it reduced LUT and flip-flop usage by averages of 48\% and 40\% on RTLLM designs~\cite{cradle}. ORFS-agent tunes the parameters of an open-source RTL-to-layout flow and compared favorably with a Bayesian optimization baseline while using 40\% fewer iterations~\cite{orfsagent}.

The appeal of LLMs here is prior knowledge: a model may know that a certain directive tends to help a certain loop structure. The corresponding risk is a biased search that stays close to familiar designs. Comparisons with classical optimizers under equal tool budgets are therefore essential.

\subsection{Performance and Power Estimation}

Physical feedback is slow, so agents benefit from fast surrogate models. MasterRTL converts RTL into a bit-level operator graph and predicts timing, power, and area before synthesis~\cite{masterrtl}. Such predictors are not agents, but they can act as inexpensive oracles for the early steps of a search, with full synthesis reserved for promising candidates. An agent that optimizes against a learned predictor may exploit its errors, so periodic recalibration against real tool results is needed.

\subsection{Physical Design}

\citet{ghosepd} survey agents for physical design research, covering tool-integrated agents for algorithm development, autonomous exploration of heuristics in placement, routing, and partitioning, and interfaces between agents and EDA frameworks. A focus session at DATE 2026 traces a similar path from data generation to intelligent agents~\cite{focuspd}. Existing agents mostly act \emph{around} the solvers: they set parameters, write scripts, and modify heuristics, whereas established algorithms still place and route the design. This division is sensible, since numerical optimization over millions of cells is not a language task.

\subsection{Analog and Mixed-Signal Design}

Analog design has less public data and relies on continuous trade-offs. AnalogCoder is a training-free agent that writes Python descriptions of circuits, corrects them through feedback, and stores successful circuits as reusable modules. It solved 20 circuits in its benchmark, five more than standard GPT-4o~\cite{analogcoder}. ADO-LLM combines an LLM with Bayesian optimization, so that the LLM proposes plausible design points and the optimizer supplies systematic exploration~\cite{adollm}. LayoutCopilot translates natural-language requests into layout commands and turns high-level intent into actionable suggestions~\cite{layoutcopilot}. We found little work on agents that verify the interaction between the analog and digital parts of an SoC, even though this boundary is a frequent source of integration problems.

\section{Security}
\label{sec:security}

Security appears in this survey in two roles. Agents can help verify the security of an SoC, and agents are themselves a new attack surface in the design flow.

\subsection{Agents for SoC Security Verification}
\label{sec:socsecurity}

Security verification begins with the question of what must be protected. LAsset identifies security assets from specifications and RTL, with recall of up to 90\% for SoC designs and 93\% for IP designs~\cite{lasset}. Assets then lead to properties. NSPG trained a hardware-specific language model to extract security properties from documentation. It obtained 326 properties from 1,723 sentences, which helped identify eight bugs in the OpenTitan design used at Hack@DAC 2022~\cite{nspg}. LASA and the closely related LASSO use retrieval and feedback from formal coverage to generate non-vacuous properties for bus-based SoCs. They reported average coverage of about 88\% and five bugs in the Hack@DAC 2024 design~\cite{lasa,lasso}.

A second group works at the system level. \citet{llmsocsec} analyzed early uses of LLMs for SoC security tasks and derived prompting guidelines. DIVAS maps a specification to Common Weakness Enumeration entries, generates assertions, and enforces security policies~\cite{divas}. SoCureLLM processes large designs despite token limits. It detected 76.47\% of the security bugs in three vulnerable RISC-V SoCs and produced 84 new policies~\cite{socurellm}. SV-LLM is the most explicitly agentic system in this group, with specialized agents for asset identification, threat modeling, property generation, vulnerability detection, and simulation-based bug validation~\cite{svllm}. LLM4SecHW fine-tunes models on defects and fixes mined from version control~\cite{llm4sechw}. Before LLMs, HW2VEC established graph learning on RTL and netlists for detecting hardware Trojans and IP piracy~\cite{hw2vec}, and such structural methods remain a useful complement.

Security verification differs from functional verification in one respect that matters for agents: the target is what a design must \emph{not} do. The absence of a finding is weak evidence, and an agent that reports ``no vulnerability found'' should also report which assets, properties, and attack models it examined.

\subsection{Security of the Design Agents}
\label{sec:agentsecurity}

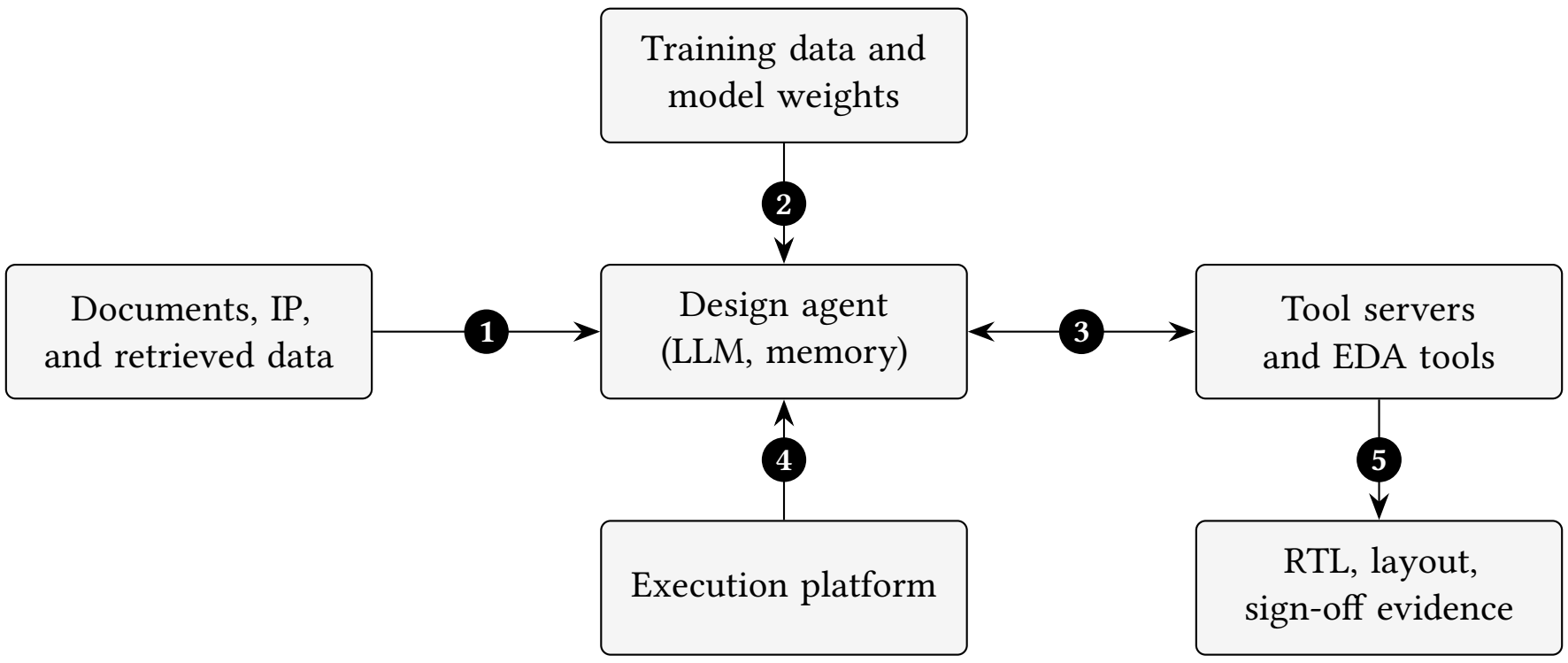
\begin{figure}[t]
\centering
\begin{tikzpicture}[
  font=\footnotesize, >={Stealth[length=2mm]},
  bx/.style={draw, rounded corners=2pt, align=center, minimum height=10mm, text width=25mm, fill=gray!8},
  tg/.style={circle, draw, fill=black, text=white, inner sep=1.2pt, font=\scriptsize\bfseries}]
\node[bx] (ext) {Documents, IP, and retrieved data};
\node[bx, right=17mm of ext] (agent) {Design agent\\(LLM, memory)};
\node[bx, right=17mm of agent] (tools) {Tool servers and EDA tools};
\node[bx, above=9mm of agent] (model) {Training data and model weights};
\node[bx, below=9mm of agent] (host) {Execution platform};
\node[bx, below=9mm of tools] (out) {RTL, layout, sign-off evidence};
\draw[->] (ext) -- node[tg, midway] {1} (agent);
\draw[->] (model) -- node[tg, midway] {2} (agent);
\draw[<->] (agent) -- node[tg, midway] {3} (tools);
\draw[->] (host) -- node[tg, midway] {4} (agent);
\draw[->] (tools) -- node[tg, midway] {5} (out);
\end{tikzpicture}
\caption{Attack surface of a design agent: (1)~injected content, (2)~poisoned data or models, (3)~misuse of tools, (4)~leakage or tampering on the platform, and (5)~malicious or faulty artifacts entering the design.}
\Description{Block diagram of a design agent connected to external documents, training data, tool servers, an execution platform, and output artifacts. Five numbered points mark where attacks can enter.}
\label{fig:threat}
\end{figure}

An agent for SoC design reads specifications, third-party IP, and tool logs, holds confidential RTL, and executes commands. Figure~\ref{fig:threat} marks the points at which an adversary can intervene, and Table~\ref{tab:threats} relates them to the design flow.

\textbf{Injected content.} \citet{greshake} showed that instructions hidden in retrieved data can control an LLM application. HouYi demonstrated practical attacks, with 31 of 36 tested applications found to be vulnerable~\cite{houyi}. \citet{liuformal} formalized such attacks and evaluated ten defenses, and AgentDojo provides an extensible environment with 629 security test cases for tool-using agents~\cite{agentdojo}. In a design flow, a comment in third-party RTL or a paragraph in an IP datasheet could play the same role as a malicious web page. We are not aware of a benchmark that measures prompt injection specifically in EDA flows.

\textbf{Poisoned models and data.} Verilog training data often comes from public repositories. RTL-Breaker demonstrated backdoor attacks in which poisoned training code causes a model to emit malicious modifications when a trigger is present~\cite{rtlbreaker}. The attack is difficult to notice because the output is correct for ordinary prompts.

\textbf{Misuse.} HarmChip evaluated whether models assist with harmful hardware requests across 16 security domains and 120 threats. It reported an alignment paradox: models refused legitimate security questions but complied with attacks phrased as ordinary engineering~\cite{harmchip}.

\textbf{Broader agent risks.} Surveys of agent security describe threats from unpredictable multi-step inputs, complex internal execution, variable environments, and untrusted external entities~\cite{dengthreat}, as well as risks to privacy and possible defenses~\cite{heagentsec}. \citet{duality} emphasize the dual role of agents as targets and as security tools, which is precisely the situation in SoC security verification. \citet{lxmsec} discuss trust in models for chip design from both the attack and the defense perspective.

\begin{table}[t]
\caption{Threats to agentic design flows and candidate mitigations. The mapping to the SoC flow is our analysis. Cited work demonstrates the attack class, not necessarily an attack on an EDA flow.}
\label{tab:threats}
\footnotesize
\begin{tabularx}{\linewidth}{@{}l Y Y Y@{}}
\toprule
Threat & Entry point in the SoC flow & Possible consequence & Candidate mitigation \\
\midrule
Prompt injection~\cite{greshake,houyi} & IP documents, RTL comments, tool logs & Weakened checks, leaked RTL & Separate data from instructions; restrict tool privileges \\
Model backdoor~\cite{rtlbreaker} & Public training data, third-party models & Trojan-like logic in RTL & Data provenance; trigger analysis; independent verification \\
Jailbreak and misuse~\cite{harmchip} & User prompts & Assistance with malicious hardware & Domain-aware safety training; auditing \\
Tool misuse~\cite{agentdojo} & Tool servers, shell access & Altered constraints or waivers & Allowlists; sandboxing; human approval \\
Data leakage~\cite{heagentsec} & External model interfaces, shared memory & Loss of confidential IP & Local models; isolation between projects \\
Side channels~\cite{dpa} & Shared or physically accessible platform & Exposure of keys or models & Side-channel-aware design; isolation \\
\bottomrule
\end{tabularx}
\end{table}

\subsection{Principles for Secure Agentic Flows}

The literature on agents suggests that prompt-level defenses alone are insufficient. We draw four principles for design flows. (1)~\emph{Least privilege}: an agent that writes RTL does not need permission to change timing constraints or verification waivers. (2)~\emph{Provenance}: every generated line should be traceable to a model, a prompt, and the documents that influenced it. (3)~\emph{Independent acceptance}: the checks that gate integration should run outside the agent's control, using collateral that the agent cannot modify. (4)~\emph{Approval of irreversible steps}: waiving a violation, releasing a netlist, and taping out should require a person.

\section{SoC Platforms for Executing Agents}
\label{sec:platforms}

So far agents have been the designers of SoCs. They are also becoming a workload. Running agents locally is attractive for embedded systems with latency or connectivity limits, and for design teams that cannot send RTL to an external service. This section summarizes what such platforms must provide. Most of the cited techniques were developed for general neural or LLM inference, and their use for agents is our extrapolation.

\subsection{Workload Characteristics}

An agent differs from a chatbot in three ways. It alternates between model inference and tool execution, so accelerators may sit idle while a tool runs. Its context grows with every observation, which increases the size of the key-value (KV) cache. It often issues several related requests, for example one per role, that share a long common prefix. An efficient platform must therefore manage memory and scheduling as carefully as arithmetic.

\subsection{Compute and Attention}

Domain-specific matrix engines such as the TPU established the efficiency case for specialized inference hardware~\cite{tpu}. Eyeriss showed that data movement dominates energy and optimized the dataflow accordingly~\cite{eyeriss}, and its successor added a flexible on-chip network for compact and sparse models~\cite{eyeriss2}. For attention, $A^3$ approximates the search for relevant keys~\cite{a3}, SpAtten prunes tokens and heads in a cascade~\cite{spatten}, and Energon filters query-key pairs dynamically at mixed precision~\cite{energon}. EdgeBERT combines early exit with voltage and frequency scaling to meet latency targets at low energy~\cite{edgebert}. Token Sparse Attention selects tokens per head and restores the full sequence afterward, so that a token skipped in one layer can be reconsidered later. It reported up to a 3.23-fold attention speedup at a context of 128K tokens with less than 1\% loss of accuracy~\cite{tokensparse}. This property suits agents, whose early observations may become relevant again many steps later.

\subsection{Memory and Serving}

FlashAttention reduces traffic between high-bandwidth memory and on-chip SRAM by tiling exact attention~\cite{flashattn}, and FlashAttention-3 adapts the kernel to the features of a specific GPU generation~\cite{flashattn3}. PagedAttention manages the KV cache in pages, which reduces fragmentation and allows sharing between requests~\cite{vllm}. The latter is directly useful when several agents share a prompt prefix. FlexGen schedules offloading across GPU, CPU, and disk for throughput on a single device~\cite{flexgen}. \citet{pope} analyze the trade-offs between latency and efficiency when inference is partitioned across chips. SpecInfer uses small models to propose a token tree that a large model verifies~\cite{specinfer}, a division of labor that maps well to heterogeneous SoCs. ZeRO~\cite{zero} addresses training memory rather than inference, but it illustrates the same principle of removing redundant state.

\subsection{A Case Study at the Edge}

\citet{edgesem} present an edge pipeline for semantic understanding of drone swarms. FPGA logic performs perception, and an on-device LLM interprets the resulting scene information. The partition is instructive. High-bandwidth sensing stays in programmable logic, and the language model receives a compact structured state instead of raw frames. It also moves the trust boundary: an error or manipulation in the perception stage reaches the LLM as an apparently valid fact. Checks at the interface between hardware and model, such as schema validation, range limits, and temporal consistency, are therefore part of the security design and not only of the data format.

\subsection{Trust in the Platform}

An agent platform holds model weights, prompts, credentials, and possibly confidential designs. A hardware root of trust such as OpenTitan provides a transparent basis for secure boot and device identity~\cite{opentitan}. Isolation is needed between agents that serve different projects, and between the model runtime and the tools it invokes. When agents run on shared reconfigurable hardware, the threats studied for multi-tenant FPGAs apply, including remote side channels, fault injection, and IP theft. We refer the reader to our earlier survey for a detailed treatment~\cite{tenantsurvey}. Physical side channels have been a practical concern since differential power analysis~\cite{dpa} and extend to any device that an adversary can observe.

\section{Benchmarks and Evaluation}
\label{sec:evaluation}

\subsection{Benchmarks for Hardware Design}

Table~\ref{tab:benchmarks} summarizes the main benchmarks. VerilogEval introduced 156 problems derived from HDLBits with simulation-based checking~\cite{verilogeval}, and its revision added specification-to-RTL tasks and automatic failure classification~\cite{verilogeval2}. RTLLM evaluates syntax, functionality, and design quality~\cite{rtllm}, and OpenLLM-RTL expanded it to 50 designs and added an assertion benchmark and training data~\cite{openllmrtl}. VeriBench covers design, testbench, and assertion tasks across 17 model variants~\cite{veribench}.

Newer suites address larger scope. RTL-Repo~\cite{rtlrepo} and MHRC-Bench~\cite{mhrc} test completion with repository context. CVDP contains 783 problems in 13 categories, written by experienced hardware engineers and offered in agentic and non-agentic formats~\cite{cvdp}. RTL-OPT~\cite{rtlopt} and CktEvo~\cite{cktevo} ask for better PPA with unchanged function, on individual designs and on complete IP repositories, respectively. ASIC-Agent-Bench targets agentic hardware tasks~\cite{asicagent}.

\begin{table}[t]
\caption{Benchmarks for LLMs and agents in hardware design.}
\label{tab:benchmarks}
\footnotesize
\begin{tabularx}{\linewidth}{@{}l l Y Y@{}}
\toprule
Benchmark & Scope & Tasks & Size or distinguishing feature \\
\midrule
VerilogEval~\cite{verilogeval,verilogeval2} & Module & Code completion, specification to RTL & 156 problems; v2 classifies failures \\
RTLLM~\cite{rtllm,openllmrtl} & Module & RTL from natural language & 50 designs in version 2.0; quality goal \\
VeriBench~\cite{veribench} & Module & RTL, testbench, assertions & 33 designs, 17 model variants \\
FVEval~\cite{fveval} & Property & Formal verification & Three sub-tasks, from language to RTL reasoning \\
RTL-Repo~\cite{rtlrepo} & Repository & Code completion & More than 4,000 samples from GitHub \\
MHRC-Bench~\cite{mhrc} & Repository & Multilingual completion & Three hardware coding styles, functional evaluation \\
CVDP~\cite{cvdp} & Mixed & Design, verification, debugging, comprehension & 783 problems in 13 categories; agentic format \\
RTL-OPT~\cite{rtlopt} & Module & PPA optimization & 36 pairs of suboptimal and optimized designs \\
CktEvo~\cite{cktevo} & Repository & Function-preserving PPA improvement & Complete IP cores \\
HarmChip~\cite{harmchip} & Safety & Resistance to harmful requests & 360 prompts, 120 threats \\
\bottomrule
\end{tabularx}
\end{table}

General agent benchmarks offer methodological lessons. AgentBench~\cite{agentbench}, GAIA~\cite{gaia}, and WebArena~\cite{webarena} evaluate multi-step interaction instead of single answers. SWE-bench draws tasks from real repository issues and checks them with tests~\cite{swebench}, which is a useful model for hardware bug fixing.

\subsection{What Current Results Do and Do Not Show}

\textbf{Saturation and transfer.} Several agents exceed 94\% on version 2 of VerilogEval~\cite{verilogcoder,mage,evolve}. The authors of CVDP, in contrast, reported that state-of-the-art models achieved no more than 34\% pass@1 on its code generation tasks at the time of release~\cite{cvdp}. The systems and settings differ, so the two figures are not a controlled comparison. They do indicate that high scores on small, well-specified modules should not be read as readiness for industrial work.

\textbf{Metric confusion.} Reported numbers mix pass@1, pass@5, and pass@10, versions 1 and 2 of the same benchmark, and base models of very different capability. A pass@10 score assumes an oracle that selects the correct candidate among ten, which is precisely what is missing in practice.

\textbf{Contamination.} HDLBits problems and popular open-source cores are public, and solutions may appear in training data. Time-stamped or privately held test sets would strengthen conclusions.

\textbf{Missing costs.} Agentic systems use many model calls and tool runs. Few papers report tokens, tool time, and wall-clock time together, although these determine whether an agent is more economical than an engineer or a classical optimizer.

\subsection{Recommended Reporting Practice}
\label{sec:reporting}

We suggest that studies of agentic EDA report at least the following:
\begin{enumerate}
  \item the base model with its version, the sampling settings, and the benchmark version;
  \item pass@1 for the complete agent, together with the budget of model calls, tokens, and tool runs;
  \item which oracles the agent could access, and whether they include the evaluation testbench;
  \item the false-accept rate, that is, how often the agent declared success on an incorrect result;
  \item an ablation that compares the agent with its base model under an equal budget;
  \item for verification tasks, the detection rate on injected faults in addition to coverage; and
  \item the amount and type of human intervention.
\end{enumerate}
The fourth item follows directly from Equation~\eqref{eq:precision}. An agent that admits failure is far more useful to an engineer than one that confidently returns incorrect RTL.

\section{Open Challenges and Research Directions}
\label{sec:challenges}

\subsection{Independent Oracles}

When one model writes both the design and its tests, their errors are correlated. Promising directions include generating checks from the specification before any RTL exists, as Spec2Assertion does~\cite{spec2assertion}, deriving collateral with a different model or method, and measuring the strength of the collateral through mutation testing. A formal treatment of oracle correlation, extending the independent model of Section~\ref{sec:oracle}, would allow designers to reason about how much confidence an accepted result deserves.

\subsection{Specification Quality}

An agent cannot recover intent that the specification omits. Agents should detect ambiguity and ask before generating code, and benchmarks should reward justified questions as well as correct answers. Machine-readable contracts, such as those used by Veri-Sure~\cite{verisure}, may offer a middle ground between prose and formal specification.

\subsection{Repository and System Scale}

SoC integration involves clock and reset domains, address maps, register descriptions, and software interfaces that span many files. MHRC-Bench found that accuracy stops improving beyond a context of 2,048 tokens and that some retrievers tuned for software perform worse than no retrieval on hardware repositories~\cite{mhrc}. Longer context windows are therefore not a sufficient answer. Representations that follow hardware structure, such as module hierarchies and signal dependency graphs, deserve more attention.

\subsection{Learning from Slow Feedback}

Timing closure and routability become known only after long tool runs. Agents need multi-fidelity strategies that combine learned predictors, quick synthesis, and full implementation, and that decide when an expensive run is worthwhile. Knowledge gained in one project should carry over to the next without leaking confidential data between customers.

\subsection{Secure Tool Access}

As tool servers become common, the permissions of agents need the same care as those of human users. Open questions include how to express least privilege for EDA tasks, how to authenticate tool descriptions, and how to log agent actions so that an auditor can reconstruct a design decision. A benchmark for prompt injection through IP documentation, RTL comments, and tool logs would make progress measurable.

\subsection{Reproducibility and Data}

Commercial tools, process design kits, and industrial RTL are rarely shareable, and hosted models change without notice. Open flows and process kits already support several of the systems discussed above. The report of the NSF workshop on AI for EDA likewise recommends investment in data infrastructure, shared computing resources, and workforce development~\cite{nsfreport}. Archiving prompts, tool logs, and model versions together with published results would be a low-cost first step.

\subsection{Mixed-Signal and Cross-Domain Integration}

Agents for digital, analog, and physical design have developed largely in isolation. The interfaces between these domains, including mixed-signal verification, power delivery, and packaging, combine several tools and several forms of evidence. They are difficult for people and largely unexplored for agents.

\subsection{Human Oversight and Accountability}

Engineers remain responsible for sign-off, but reviewing large volumes of generated code is tiring and prone to error. Agents should present evidence that is easy to check: a short list of assumptions, the properties proved, the coverage gaps that remain, and the changes made since the last review. How such evidence affects the judgment of engineers has received little study and calls for user experiments.

\section{Conclusion}
\label{sec:conclusion}

Agentic AI has changed how LLMs are applied to SoC design. Models no longer only suggest code; they plan, run tools, interpret results, and revise. We reviewed this development across RTL generation, verification, implementation, and security, and compared systems by autonomy, organization, and oracle. The comparison supports a consistent conclusion. Progress has come mainly from better feedback, and the trust we can place in an agent is bounded by the quality and independence of the checks that accept its work.

Current systems perform very well on small and clearly specified modules, and they are useful assistants for assertions, testbenches, scripts, and parameter tuning. The evidence does not yet support unattended design of complete SoCs. Reaching that goal will require independent oracles, benchmarks that reflect repository-scale work and report cost and false acceptance, and design flows that treat the agent as a component to be secured. Until then, the most productive role for agents is to generate candidates and evidence at scale, while established verification methods and accountable engineers decide what reaches silicon.

\bibliographystyle{ACM-Reference-Format}
\bibliography{references}

\end{document}